\documentclass[10pt,journal,letterpaper]{IEEEtran}
\usepackage{amsmath,amsfonts}
\usepackage{algorithmic}
\usepackage{algorithm}
\usepackage{array}
\usepackage[caption=false,font=normalsize,labelfont=sf,textfont=sf]{subfig}
\usepackage{textcomp}
\usepackage{stfloats}
\usepackage{url}
\usepackage{verbatim}
\usepackage{graphicx}
\usepackage{cite}
\usepackage{xcolor}
\usepackage{bm}
\usepackage{amsthm}

\newtheorem{proposition}{Proposition}
\newtheorem{lemma}{Lemma}
\newtheorem{corollary}{Corollary}

\begin{document}

\title{Mission-Time-Constrained ${\bf SC^3}$ Co-Design for the Internet of Embodied AI Agents}

\author{Yueshan~Lin, Jia~Zhang, Wei~Feng,~\IEEEmembership{Senior Member,~IEEE}, Yongxu~Zhu,~\IEEEmembership{Senior Member,~IEEE},\\
        Yunfei~Chen,~\IEEEmembership{Fellow,~IEEE}, Ning~Ge,~\IEEEmembership{Member,~IEEE}, and Tony~Q.~S.~Quek,~\IEEEmembership{Fellow,~IEEE}%
%\thanks{\textit{(Corresponding author: Wei Feng.)}}%
\thanks{Yueshan Lin, Jia Zhang, Wei Feng, and Ning Ge are with the Department of Electronic Engineering, State Key Laboratory of Space Network and Communications, Tsinghua University, Beijing 100084, China (e-mail: \mbox{lin-ys17@tsinghua.org.cn}; \mbox{jia-zhang@tsinghua.edu.cn}; \mbox{fengwei@tsinghua.edu.cn}; \mbox{gening@tsinghua.edu.cn}).}%
\thanks{Yongxu Zhu is with the National Mobile Communications Research Laboratory, Southeast University, Nanjing 210096, China, and also with Purple Mountain Laboratories, Nanjing 211111, China (e-mail: \mbox{yongxu.zhu@seu.edu.cn}).}%
\thanks{Yunfei Chen is with the Department of Engineering, Durham University, Durham DH1 3LE, U.K. (e-mail: \mbox{yunfei.chen@durham.ac.uk}).}%
\thanks{Tony Q. S. Quek is with the Singapore University of Technology and Design, Singapore 487372, and also with the Department of Electronic Engineering, Kyung Hee University, Yongin-si 17104, South Korea (e-mail: \mbox{tonyquek@sutd.edu.sg}).}%
}

\maketitle

\begin{abstract}
In future emergency-response scenarios, embodied artificial intelligence (AI) agents are envisioned to perform rescue tasks. Given their limited individual capabilities, these agents need to form an Internet of Embodied AI Agents (IoA) to exchange information and cooperate. To establish such an IoA, an edge information hub (EIH) integrating communication and computing modules can connect the agents and perform mission-oriented inference, with an autonomous aerial vehicle (AAV) serving as a viable deployment platform in disaster areas. The agents and the EIH work synergistically to accomplish complex tasks, which can typically be modeled as the orchestration of multiple coupled sensing-communication-computing-control (${\bf SC^3}$) closed loops. In practice, the limited time available for rescue imposes a finite control horizon, while the loops must share limited communication and computing resources. We therefore propose a mission-time-constrained ${\bf SC^3}$ co-design framework for the IoA. Specifically, we jointly optimize the cycle-time allocation, bandwidth allocation, EIH transmit power, computing frequency, and control estimation error covariances to minimize the mean finite-horizon linear quadratic regulator (LQR) cost. For fixed resource allocations, we derive a closed-form expression for the optimal cycle-time allocation and adopt a deterministic approximation of the ergodic rate. The resulting problem admits an equivalent inequality-based reformulation, which we solve using successive convex approximation (SCA). Simulation results under resource constraints demonstrate that the proposed co-design reduces the mean LQR cost by 24\% on average compared with four benchmarks.
\end{abstract}


\section{Introduction}
Safe and efficient emergency response can save lives and reduce economic losses in disasters such as floods, fires, and explosions. Embodied artificial intelligence (AI) agents are envisioned to support various rescue operations \cite{Intro-01}. However, the capabilities of individual agents are often limited. Effective rescue operations therefore require cooperation among multiple agents, supported by an Internet of Embodied AI Agents (IoA) that enables information exchange among them. An edge information hub (EIH) integrating communication and computing modules can connect and serve these agents. In disaster areas where terrestrial networks are unavailable or damaged, the EIH can be deployed on an autonomous aerial vehicle (AAV) \cite{Intro-02}. In this IoA system, each cooperative rescue task is executed through a sensing-communication-computing-control (${\bf SC^3}$) closed loop \cite{RW2-06,Intro-03}. The agents' roles depend on the specific task, and the same agent may assume different roles in different tasks. Within each loop, one agent transmits its sensing data to the EIH, which performs mission-oriented inference to generate control commands for another agent. The latter executes the commands, and the former observes the resulting changes in the next cycle~\cite{RW2-08}. For example, in robot-assisted firefighting, one agent can monitor the fire and the water jet, while another adjusts the nozzle orientation in response to control commands from the EIH~\cite{Intro-Fire-01}.

A central challenge in designing an EIH-enabled IoA system is to ensure closed-loop control performance throughout the finite rescue mission. Emergency rescue operations have a ``golden time'' window during which timely intervention is critical to containing the disaster and reducing casualties and losses \cite{Intro-04}. This time requirement gives rise to three challenges in system design. First, unlike many existing studies that optimize individual components of a closed loop separately, closed-loop performance-oriented design requires the joint optimization of communication, computing, and control, which substantially increases the design complexity \cite{RW2-00}. Second, existing studies on communication, computing, and control co-design have primarily focused on asymptotic average performance. However, the rescue window may be too short for the closed-loop system to reach steady state, making it essential to explicitly account for transient performance over a finite horizon \cite{RW3-07}. Third, the size, weight, and energy constraints of the AAV limit the communication and computing resources available to its onboard EIH \cite{Intro-06}. Because these resources must be shared among multiple closed loops, their efficient allocation is critical to finite-horizon control performance.

Motivated by these challenges, we investigate the joint design of communication, computing, and control in an EIH-enabled IoA system under a mission time constraint. Our objective is to minimize the mean finite-horizon linear quadratic regulator (LQR) cost across all ${\bf SC^3}$ loops. To this end, we jointly optimize the cycle-time allocation, bandwidth allocation, EIH transmit power, computing frequency, and control estimation error covariances. Unlike studies based on asymptotic tradeoffs, our formulation explicitly accounts for the finite mission horizon and resource contention among multiple ${\bf SC^3}$ loops, thereby providing a design better suited to emergency rescue.

\subsection{Related Work}
In an IoA, the physical actions of one agent may depend on sensing data collected by another. To support such cooperation in unmanned operations, Fang {\it et al.}~\cite{Intro-03} proposed the ${\bf SC^3}$ loop as the basic unit of network design. Resource allocation among multiple ${\bf SC^3}$ loops has also been investigated in robotic systems~\cite{RW2-08}. For time-critical rescue missions, however, these loops must share the limited communication and computing resources of the EIH. Ensuring closed-loop control performance within the available mission time therefore motivates mission-time-constrained ${\bf SC^3}$ co-design.

\textit{1) Communication and Computing Co-Design:} When a computing task is offloaded to an edge platform, its execution depends on both data transmission and processing. This coupling has motivated communication and computing co-design in mobile edge computing (MEC) networks. In AAV-assisted MEC networks, communication and computing resources have been jointly optimized to maximize the number of processed bits~\cite{RW1-01}, minimize task execution latency~\cite{RW1-02}, or reduce the energy consumption of mobile users~\cite{RW1-03}. Yu {\it et al.}~\cite{RW1-04} jointly optimized task splitting and resource allocation to minimize the weighted sum of service delay and AAV energy consumption. Ding {\it et al.}~\cite{RW1-05} investigated secure computation efficiency in the presence of an eavesdropper.

With multiple AAVs, cooperation among edge platforms offers further opportunities to improve computing performance. Existing studies have investigated joint AAV deployment, task offloading, and resource allocation to minimize system energy consumption~\cite{RW1-06}; AAV movement and user association to reduce latency and energy consumption~\cite{RW1-07}; and cooperative service caching to minimize the maximum task completion latency~\cite{RW1-08}. Although these studies improve the efficiency of data transmission and processing, their optimization objectives do not directly capture the closed-loop control performance of embodied AI agents.

\textit{2) Communication and Control Co-Design:} To capture the impact of communication on control performance, extensive research has investigated communication and control co-design, commonly adopting the LQR cost as the control performance metric~\cite{RW2-00}. For single-loop systems, Gatsis {\it et al.}~\cite{RW2-01} jointly designed the control input and transmit power over a fading channel to minimize the combined LQR cost and power consumption. For delay-sensitive control systems, Zhao {\it et al.}~\cite{RW2-02} optimized communication parameters to minimize control latency subject to a control performance requirement. Maity {\it et al.}~\cite{RW2-03} considered multiple communication links with different delays and prices and jointly optimized the control law and link selection. Wang {\it et al.}~\cite{RW2-04} investigated the impact of information freshness on control performance in a system with multiple sensors.

For systems with multiple closed loops, the relationship between communication rate and control cost provides a basis for allocating shared resources among the loops. Kostina and Hassibi~\cite{RW2-05} introduced the rate--cost function and derived lower bounds on the information rate required to achieve a given LQR cost. Building on this rate--cost tradeoff, Lei {\it et al.}~\cite{RW2-06} optimized AAV transmit power allocation in integrated satellite--AAV networks. Shen {\it et al.}~\cite{RW2-07} jointly optimized bandwidth and computing frequency in an AAV--robot rescue system using successive convex approximation (SCA). Fang {\it et al.}~\cite{RW2-08} further investigated the joint allocation of bandwidth, transmission time, and central processing unit (CPU) frequency in a multi-${\bf SC^3}$-loop system. In an EIH-enabled network supporting both edge and cloud computing, Lei {\it et al.}~\cite{RW2-09} incorporated sensing-data splitting into communication and computing resource allocation. Yang {\it et al.}~\cite{RW2-10} and Han {\it et al.}~\cite{RW2-11} formulated joint design objectives that combine the LQR cost with energy consumption and communication reliability, respectively.

The resource allocation schemes in~\cite{RW2-06,RW2-08,RW2-07,RW2-09} rely on the long-term average LQR cost. As the control horizon increases, the contribution of the initial cycles to this average diminishes. In a short rescue mission, however, these transient cycles may constitute a substantial fraction of the mission and strongly affect overall control performance.
% Use the acronym 'LQR' 'EIH'

\textit{3) Mission-Time-Constrained ${\bf SC^3}$ Co-Design:} A key question in mission-time-constrained ${\bf SC^3}$ co-design is when to transmit information over a finite control horizon. Molin and Hirche~\cite{RW3-01} added a fixed penalty to the quadratic control cost for each measurement transmitted from the sensor to the controller. Shi {\it et al.}~\cite{RW3-02} considered a system in which the controller could communicate with the plant only a limited number of times. Soleymani {\it et al.}~\cite{RW3-03} derived an optimal policy combining value-of-information-based triggering and certainty-equivalent control.

Practical communication constraints further complicate the design of control and transmission strategies. Palmisano {\it et al.}~\cite{RW3-04} derived an optimal finite-horizon control law that accounts for random delays and packet losses on both the sensor--controller and controller--actuator links. Under constant transmission delays and limited bandwidth, Share Pasand and Montazeri~\cite{RW3-05} jointly investigated control and transmission scheduling. Ayan {\it et al.}~\cite{RW3-06} further considered multiple wireless control loops sharing communication channels and developed an optimal finite-horizon scheduling policy to minimize the normalized mean squared estimation error.

Another key question concerns the amount of information required to achieve a given control performance over a finite horizon. From an information-theoretic perspective, Tanaka {\it et al.}~\cite{RW3-07} established a fundamental relationship between the finite-horizon linear quadratic Gaussian (LQG) control cost and directed information. They showed that the minimum directed information required to meet a prescribed LQG cost target admits a semidefinite programming formulation. Sabag {\it et al.}~\cite{RW3-08} extended this framework by allowing the controller to access noisy measurements as side information.

In an EIH-enabled IoA system, the amount of control information delivered to each ${\bf SC^3}$ loop depends on both communication and computing resources. The loops compete for these resources in each cycle, and the resulting estimation errors propagate across cycles and affect subsequent control performance. Existing studies do not explicitly address how to jointly allocate these shared resources across both loops and cycles to minimize the mean finite-horizon LQR cost.

\subsection{Main Contributions}
Although various aspects of EIH-enabled IoA systems have been investigated, a unified treatment of the finite control horizon and the EIH's limited communication and computing resources shared among multiple loops remains limited. This paper addresses this gap by jointly designing communication, computing, and control for time-critical rescue missions, with the objective of minimizing the mean finite-horizon LQR cost across all loops. The main contributions are summarized as follows.
\begin{itemize}
	\item We model an EIH-enabled IoA system for disaster relief in which cooperation among embodied AI agents is characterized on a per-task basis. For each cooperative task, two embodied AI agents and the shared AAV-mounted EIH form an ${\bf SC^3}$ closed loop. Within each loop, mission-oriented inference at the EIH converts the sensing data provided by one agent into control information for the physical actions of another agent. An agent may provide sensing data for one task while executing rescue actions for another. Finite-horizon control performance is explicitly considered to reflect the stringent time requirements of emergency response.
	\item We formulate a joint optimization problem that minimizes the mean finite-horizon LQR cost across the ${\bf SC^3}$ loops. The problem jointly optimizes the cycle-time allocation, bandwidth allocation, EIH transmit power, computing frequency, and control estimation error covariances across multiple closed-loop cycles, subject to per-cycle constraints on the total communication and computing resources. By linking the closed-loop negentropy rate (CNER) of each cycle to the evolution of the control estimation error covariances, the formulation explicitly captures both the coupling across successive cycles and resource competition among the loops. Resource allocation can therefore account for its impact on both current and subsequent control performance within the finite mission horizon.
	\item For fixed communication and computing resources, we establish the relationship between CNER and cycle-time allocation and derive the optimal cycle-time allocation in closed form. We then adopt a deterministic approximation of the ergodic rate to eliminate the expectation over channel fading and obtain an equivalent inequality-based reformulation of the resulting problem. Based on this reformulation, we develop an iterative SCA algorithm and establish its recursive feasibility and the convergence of its objective-value sequence.
	\item We evaluate the proposed scheme in the resource-constrained regime of the considered illustrative control systems. Simulation results show that it reduces the mean LQR cost by 24\% on average compared with four benchmarks and demonstrate the benefits of jointly allocating the total communication and computing resources across multiple ${\bf SC^3}$ loops.
\end{itemize}

The remainder of this paper is organized as follows. Section~\ref{sec:model} presents the EIH-enabled IoA system model. Section~\ref{sec:solution} formulates the finite-horizon optimization problem and develops an iterative solution algorithm. Section~\ref{sec:simulations} presents and discusses the simulation results, and Section~\ref{sec:conclusion} concludes the paper.

\section{System Model}\label{sec:model}
\begin{figure}[t]
 \centering
 \includegraphics[width=0.86\columnwidth]{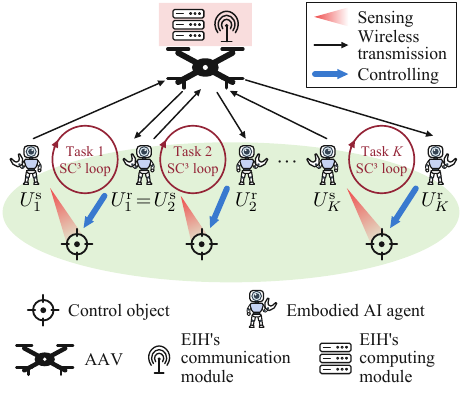}
 \caption{Illustration of the EIH-enabled IoA system. The EIH is mounted on an AAV and serves as an airborne command center. For each task, two embodied AI agents and the EIH form an ${\bf SC^3}$ closed loop. In this example, the agent executing rescue actions for task~1 also provides sensing data for task~2.}
 \label{fig system model}
\end{figure}

As illustrated in Fig.~\ref{fig system model}, we consider an EIH-enabled IoA system supporting a rescue mission comprising $K$ cooperative tasks. The EIH is mounted on an AAV and integrates communication and computing modules. Each task is represented by an ${\bf SC^3}$ closed loop. For task $k$, the agents responsible for sensing and executing rescue actions are denoted by $U_k^{\rm s}$ and $U_k^{\rm r}$, respectively. An agent may simultaneously assume different roles in different tasks; for example, $U_1^{\rm r}=U_2^{\rm s}$ in Fig.~\ref{fig system model}. Without loss of generality, the role assignments for all tasks are assumed to be given and fixed throughout the mission horizon.

Within each cycle, $U_k^{\rm s}$ observes the disaster area and can locally extract task-related features using its onboard perception and computing capabilities. It then transmits its sensing data to the EIH. The EIH's computing module performs mission-oriented inference based on the received sensing data and generates control commands, which the EIH then delivers to $U_k^{\rm r}$ for execution. Repeating this sensing, processing, and control sequence enables the agents to carry out the rescue mission. All $K$ loops operate with a common cycle duration $T^{\rm loop}$.

\subsection{Communication Model}
We first present the communication model for agent-to-EIH transmissions. To avoid the substantial overhead of channel estimation, we assume that system design relies solely on large-scale channel state information (CSI). Accordingly, ergodic data rates are adopted for system design\footnote{The closed-loop cycle duration $T^{\rm loop}$ is assumed to be much longer than the channel coherence time, which justifies the use of ergodic rates.}. The closed loops employ frequency division multiple access (FDMA). Within each loop, agent-to-EIH and EIH-to-agent transmissions share the same bandwidth because they occur in different stages. The ergodic data rate from $U_k^{\rm s}$ to the EIH during cycle $t$ is given by
\begin{align}
	R^{{\rm u},k}_t & = B^k_t r^{{\rm u},k}_t, \label{R_u} \\
	r^{{\rm u},k}_t & = \mathbb{E}\left[\log_2\left(1+\frac{p^{{\rm u},k} |h^{{\rm u},k}_t|^2}{\sigma^2}\right)\right], \label{r_u}
\end{align}
where $B^k_t$ is the bandwidth allocated to closed loop $k$ during cycle $t$, $r^{{\rm u},k}_t$ is the achievable ergodic spectral efficiency, $p^{{\rm u},k}$ is the transmit power of $U_k^{\rm s}$, and $\sigma^2$ denotes the receiver noise power, which is assumed to be constant and identical for both transmission directions. The channel coefficient is $h^{{\rm u},k}_t = s^{{\rm u},k}_t\cdot l^{{\rm u},k}_t$, where $s^{{\rm u},k}_t \sim \mathcal{CN}(0,1)$ is the small-scale fading coefficient and $l^{{\rm u},k}_t$ is the large-scale channel gain. Accounting for line-of-sight (LoS) and non-line-of-sight (NLoS) propagation, the large-scale channel gain is modeled as \cite{AlHourani2014}
\begin{equation}
	l^{{\rm u},k}_t = \frac{c}{4\pi f d^{{\rm u},k}_t} 10^{-\frac{1}{20}\left( \frac{\eta_{\rm LoS}-\eta_{\rm NLoS}}{1+a\cdot \exp\{-b(\theta^{{\rm u},k}_t-a)\}} + \eta_{\rm NLoS} \right)},
\end{equation}
where $d^{{\rm u},k}_t$ and $\theta^{{\rm u},k}_t$ denote the agent-to-EIH distance and elevation angle (in degrees), respectively, $(\eta_{\rm LoS},\eta_{\rm NLoS},a,b)$ are parameters of the large-scale channel model, and $f$ and $c$ are the carrier frequency and the speed of light, respectively.

The communication model for EIH-to-agent transmissions is analogous. The ergodic data rate $R^{{\rm d},k}_t$ from the EIH to $U_k^{\rm r}$ during cycle $t$ is given by
\begin{align}
	R^{{\rm d},k}_t & = B^k_t r^{{\rm d},k}_t, \label{R_d} \\
	r^{{\rm d},k}_t & = \mathbb{E}\left[\log_2\left(1+\frac{p^{{\rm d},k}_t |h^{{\rm d},k}_t|^2}{\sigma^2}\right)\right], \label{r_d}
\end{align}
where $r^{{\rm d},k}_t$ is the achievable ergodic spectral efficiency and $p^{{\rm d},k}_t$ is the EIH transmit power allocated to task $k$. For the channel coefficient $h^{{\rm d},k}_t = s^{{\rm d},k}_t\cdot l^{{\rm d},k}_t$, the small-scale fading coefficient is $s^{{\rm d},k}_t \sim \mathcal{CN}(0,1)$, and the large-scale channel gain $l^{{\rm d},k}_t$ satisfies
\begin{equation}
	l^{{\rm d},k}_t = \frac{c}{4\pi f d^{{\rm d},k}_t} 10^{-\frac{1}{20}\left( \frac{\eta_{\rm LoS}-\eta_{\rm NLoS}}{1+a\cdot \exp\{-b(\theta^{{\rm d},k}_t-a)\}} + \eta_{\rm NLoS} \right)},
\end{equation}
where $d^{{\rm d},k}_t$ and $\theta^{{\rm d},k}_t$ denote the EIH-to-agent distance and elevation angle (in degrees), respectively.

During cycle $t$, let $T^{{\rm u},k}_t$ denote the agent-to-EIH transmission time. The corresponding amount of transmitted data is $D^{{\rm u},k}_t = T^{{\rm u},k}_t R^{{\rm u},k}_t$. Similarly, the EIH-to-agent transmission time and the amount of transmitted data are denoted by $T^{{\rm d},k}_t$ and $D^{{\rm d},k}_t = T^{{\rm d},k}_t R^{{\rm d},k}_t$, respectively.

\subsection{Mission-Oriented Computing Model}
In the considered IoA system, the EIH facilitates cooperation among embodied AI agents by performing mission-oriented inference. For task $k$, the EIH processes the sensing data provided by $U_k^{\rm s}$ to extract the information required to control the physical actions of $U_k^{\rm r}$. For example, in robot-assisted firefighting, the EIH can infer the deviation of the water-jet landing point from the target and determine how $U_k^{\rm r}$ should adjust the nozzle orientation. We focus on the inference workload at the EIH and assume that local processing at the agents is supported by their onboard computing resources and incurs negligible additional latency.

The computational requirements of the perception-to-action process depend on both the cooperative task and the adopted inference model. We characterize these requirements using two parameters. The computing intensity $\alpha^k$ (CPU cycles/bit) denotes the average number of CPU cycles required to process one bit of sensing data. The perception-to-action conversion ratio $\rho^k$ denotes the ratio of the amount of control information generated for the actions of $U_k^{\rm r}$ to the amount of sensing data processed by the EIH. Both parameters are assumed to remain constant throughout the mission horizon.

During cycle $t$, the computing frequency allocated to closed loop $k$ is $f^{{\rm c},k}_t$ (CPU cycles/s). Given the computing time $T^{{\rm c},k}_t$, the amount of sensing data that can be processed is $D^{{\rm c},k}_t = T^{{\rm c},k}_t \frac{f^{{\rm c},k}_t}{\alpha^k}$. Accordingly, the amount of control information that can be generated is $\rho^k D^{{\rm c},k}_t$.

\subsection{Control Model}
We model the dynamics of the control systems as linear time-invariant processes. Although practical systems are typically nonlinear, they can be locally approximated by linear models for analytical tractability \cite{Prasad2011}. For closed loop $k$ during cycle $t$, the discrete-time state-transition equation is given by
\begin{equation}
	{\bf x}^k_{t+1} = {\bf A}^k {\bf x}^k_t + {\bf B}^k {\bf u}^k_t + {\bf v}^k_t, \label{state}
\end{equation}
where ${\bf x}^k_t \in \mathbb{R}^n$ is the system state, ${\bf u}^k_t \in \mathbb{R}^m$ is the control input, and ${\bf v}^k_t \in \mathbb{R}^n$ is the system noise, which follows the Gaussian distribution $\mathcal{N}({\bf 0},{\bf \Sigma}^k_{\bf v})$. In addition, ${\bf A}^k \in \mathbb{R}^{n\times n}$ and ${\bf B}^k \in \mathbb{R}^{n\times m}$ are the state-transition and control-input matrices, respectively. The initial state ${\bf x}^k_1$ follows the distribution $\mathcal{N}({\bf 0},{\bf P}^k_{1|0})$. The initial state and the system-noise samples are assumed to be mutually independent.

The finite-horizon LQR cost is adopted as the control performance metric for an ${\bf SC^3}$ closed loop and is defined as
\begin{equation}
	L^k = \mathbb{E} \left\{ \frac{1}{T} \sum_{t=1}^{T} \left[ ({\bf x}^k_{t+1})^{\rm T} {\bf Q}^k_t {\bf x}^k_{t+1} + ({\bf u}^k_t)^{\rm T} {\bf R}^k_t {\bf u}^k_t \right] \right\}, \label{finite horizon cost}
\end{equation}
where $T$ is the number of control cycles available within the mission time constraint. The matrices ${\bf Q}^k_t \in \mathbb{R}^{n\times n}$ and ${\bf R}^k_t \in \mathbb{R}^{m\times m}$ weight the state and control costs, respectively, and satisfy ${\bf Q}^k_t\succ0$ and ${\bf R}^k_t\succ0$.

Because the amount of data transmitted during each cycle is limited, the controller generally cannot access the exact system state ${\bf x}^k_t$ \cite{NairEvans2004}. Let ${\bf f}^k_t$ denote the message received by the controller, and let
\begin{equation}
	\widehat{\bf x}^k_t = \mathbb{E}[{\bf x}^k_t|\{\widehat{\bf x}^k_i\}_{i=1}^{t-1},\{{\bf f}^k_i\}_{i=1}^t]
\end{equation}
denote the minimum mean-square error estimate at the controller based on the received messages and previous state estimates. The certainty-equivalent control law ${\bf u}^k_t=-{\bf K}^k_t\widehat{\bf x}^k_t$ is used to generate control commands. The resulting finite-horizon LQR cost admits the covariance representation \cite{RW3-07}
\begin{equation}
	L^k = \frac{1}{T}\left\{{\rm Tr}({\bf S}^k_0 {\bf P}^k_{1|0})+\sum_{t=1}^{T} \left[ {\rm Tr}({\bf \Theta}^k_t {\bf P}^k_{t|t})+ {\rm Tr}({\bf S}^k_t {\bf \Sigma}^k_{\bf v}) \right] \right\}, \label{func L}
\end{equation}
with the control estimation error covariance defined as ${\bf P}^k_{t|t} = {\rm Cov}({\bf x}^k_t - \widehat{\bf x}^k_t)$. Since (\ref{finite horizon cost}) does not penalize the initial state, we set ${\bf Q}^k_0={\bf0}$. The constant matrices ${\bf S}^k_t$ and ${\bf \Theta}^k_t$ are obtained from the backward Riccati recursion \cite{RW3-07}:
\begin{align}
	\nonumber & {\bf S}^k_T = {\bf Q}^k_T, \\	
	& \left\{
	\renewcommand{\arraystretch}{1.3}
	\begin{array}{ll}
		{\bf K}^k_t = [({\bf B}^k)^{\rm T} {\bf S}^k_t {\bf B}^k + {\bf R}^k_t]^{-1} ({\bf B}^k)^{\rm T} {\bf S}^k_t {\bf A}^k, \\
		{\bf \Theta}^k_{t} = ({\bf K}^k_t)^{\rm T} [({\bf B}^k)^{\rm T} {\bf S}^k_t {\bf B}^k + {\bf R}^k_t] {\bf K}^k_t,\hspace{11mm} \forall t. \\
		{\bf S}^k_{t-1} = ({\bf A}^k)^{\rm T} {\bf S}^k_{t} {\bf A}^k - {\bf \Theta}^k_{t} + {\bf Q}^k_{t-1}, \\
	\end{array}
	\right.
\end{align}

Following \cite{Fang2025WCL}, we use the CNER to quantify the amount of effective control information delivered within an ${\bf SC^3}$ cycle. The CNER is jointly determined by sensing-data transmission, mission-oriented inference at the EIH, and control-command transmission, and is given by
\begin{multline}
 D^k_t=\min\{\rho^k\min\{D^{{\rm u},k}_t,D^{{\rm c},k}_t\},D^{{\rm d},k}_t\}\\
 =\min\left\{\rho^kT^{{\rm u},k}_tR^{{\rm u},k}_t,\rho^kT^{{\rm c},k}_t\frac{f^{{\rm c},k}_t}{\alpha^k},T^{{\rm d},k}_tR^{{\rm d},k}_t\right\}.\label{func D}
\end{multline}
The CNER and the control estimation error covariances are related through the following information constraints:
\begin{equation}
 \frac12(\log_2\det{\bf P}^k_{1|0}-\log_2\det{\bf P}^k_{1|1})\leq D^k_1.\label{constr P_11}
\end{equation}
\begin{equation}
 \frac12\log_2\frac{\det({\bf A}^k{\bf P}^k_{t|t}({\bf A}^k)^{\rm T}+{\bf\Sigma}^k_{\bf v})}{\det{\bf P}^k_{t+1|t+1}} \leq D^k_{t+1},\ t<T.\label{constr P_tt}
\end{equation}

In the resource-constrained regime considered here, the attainable CNER limits state-estimation accuracy through (\ref{constr P_11}) and (\ref{constr P_tt}). The resulting control estimation error covariances affect the LQR cost through the term ${\rm Tr}({\bf \Theta}^k_t {\bf P}^k_{t|t})$ in (\ref{func L}). For fixed control-system parameters and a fixed horizon, this is the only term directly affected by resource allocation. Joint resource optimization is therefore essential to reducing the estimation-error contribution to the finite-horizon LQR cost.

Following \cite{RW3-07}, we model the message received by the controller as
\begin{equation}
	{\bf f}^k_t = {\bf D}^k_t {\bf x}^k_t + {\bf m}^k_t.
\end{equation}
This message structure has been shown to be optimal for sum-rate minimization\footnote{Because this paper focuses on resource efficiency rather than the sum data rate, the optimality of this message structure in the present setting remains an open question.}. Here, ${\bf D}^k_t$ is the linear coefficient matrix, and ${\bf m}^k_t \sim \mathcal{N}({\bf 0},{\bf M}^k_t)$ is the rate-constrained noise. The noise vectors $\{{\bf m}^k_t\}$ are assumed to be mutually independent and independent of the initial state and system noise. Once the control estimation error covariances $\{{\bf P}^k_{t|t}\}$ are specified, we follow~\cite[Eq.~(13)]{RW3-07} and use singular value decomposition (SVD) to construct ${\bf D}^k_t$ and ${\bf M}^k_t$ such that
\begin{equation*}
 ({\bf D}^k_t)^{\rm T}({\bf M}^k_t)^{-1}{\bf D}^k_t = ({\bf P}^k_{t|t})^{-1}-({\bf P}^k_{t|t-1})^{-1},
\end{equation*}
where ${\bf P}^k_{t|t-1} = {\bf A}^k{\bf P}^k_{t-1|t-1}({\bf A}^k)^{\rm T}+{\bf\Sigma}^k_{\bf v}$ is the prediction error covariance for $t>1$.

\section{Mission-Time-Constrained ${\bf SC^3}$ Co-Design}\label{sec:solution}
\subsection{Problem Formulation}
For the considered IoA system, we aim to minimize the mean finite-horizon LQR cost across its $K$ ${\bf SC^3}$ loops under the mission time constraint. To this end, we jointly optimize the cycle-time allocation, bandwidth allocation, EIH transmit power, computing frequency, and control estimation error covariances, subject to constraints on the total communication and computing resources. The optimization problem is formulated as follows.
\begingroup
\renewcommand{\minalignsep}{0pt}
\renewcommand{\mintagsep}{2pt}
\begin{subequations} \label{p1}
	\begin{flalign}
 \makebox[3em][c]{$\displaystyle\min_{\substack{{\bf P}^k_{t|t}\succeq0\\ {\bf T}^k_t\geq0\\ {\bm\omega}^k_t\geq0}}$}\quad&\frac1K\sum_{k=1}^K L^k(\{{\bf P}^k_{t|t}\})&&\\
 \makebox[3em][c]{$\mathrm{s.t.}$}\quad& {\bf P}^k_{1|0} - {\bf P}^k_{1|1} \succeq {\bf 0}, \forall k \label{cnstr P11} &&\\
		\nonumber&\frac12(\log_2\det{\bf P}^k_{1|0}-\log_2\det{\bf P}^k_{1|1})&&\\
        &\hspace{10em}\leq D^k_1({\bf T}^k_1,{\bm\omega}^k_1),\ \forall k,\label{cnstr P11 D1} &&\\
		\nonumber& [{\bf A}^k{\bf P}^k_{t|t}({\bf A}^k)^{\rm T}+{\bf \Sigma}^k_{\bf v}] - {\bf P}^k_{t+1|t+1} \succeq {\bf 0}, &&\\
		&\hspace{14em}\forall k,\ t<T,\label{cnstr Ptt} &&\\
		\nonumber&\frac12\log_2\frac{\det({\bf A}^k{\bf P}^k_{t|t}({\bf A}^k)^{\rm T}+{\bf\Sigma}^k_{\bf v})}{\det{\bf P}^k_{t+1|t+1}}&&\\
        &\hspace{4.3em}\leq D^k_{t+1}({\bf T}^k_{t+1},{\bm\omega}^k_{t+1}),\ \forall k,\ t<T,\label{cnstr Ptt Dt} &&\\
		& T^{{\rm u},k}_t + T^{{\rm c},k}_t + T^{{\rm d},k}_t \leq T^{\rm loop}, \forall k, \forall t, \label{cnstr T} &&\\
		& \sum_{k=1}^{K} B^k_t \leq B^{\rm max}, \forall t, \label{cnstr B} &&\\
		& \sum_{k=1}^{K} p^{{\rm d},k}_t \leq p^{\rm d,max}, \label{cnstr p_d} \forall t, &&\\
		& \sum_{k=1}^{K} f^{{\rm c},k}_t \leq f^{\rm c,max}, \label{cnstr f_c} \forall t.&&
	\end{flalign}
\end{subequations}
\endgroup
where ${\bf T}^k_t=[T^{{\rm u},k}_t,T^{{\rm c},k}_t,T^{{\rm d},k}_t]^{\rm T}$ collects the time allocated to sensing-data transmission, computing, and control-command transmission, respectively, and ${\bm \omega}^k_t$ denotes the communication and computing resource variables, given by ${\bm \omega}^k_t = \{ B^k_t,p^{{\rm d},k}_t,f^{{\rm c},k}_t \}$. The inequalities ${\bf T}^k_t\geq0$ and ${\bm\omega}^k_t\geq0$ are understood component-wise. The function $L^k(\{{\bf P}^k_{t|t}\})$ is given in (\ref{func L}), and $D^k_t({\bf T}^k_t,{\bm \omega}^k_t)$ is given in (\ref{func D}). Specifically, (\ref{cnstr P11}) and (\ref{cnstr Ptt}) constrain the control estimation error covariance not to exceed the initial and predicted covariances, respectively, in the Loewner order. Constraints (\ref{cnstr P11 D1}) and (\ref{cnstr Ptt Dt}) require the available CNER to meet the control-information requirement of each cycle. Constraint (\ref{cnstr T}) requires each loop to complete all three stages within $T^{\rm loop}$. Constraints (\ref{cnstr B})--(\ref{cnstr f_c}) limit the total bandwidth, total EIH transmit power, and total computing frequency in each cycle, respectively.

We solve (\ref{p1}) in three steps. First, we derive a balanced cycle-time allocation among sensing-data transmission, computing, and control-command transmission. Second, we adopt a deterministic approximation of the ergodic spectral efficiency and introduce auxiliary variables to separate the resource relationships. Finally, under the adopted rate approximation, we obtain an equivalent inequality-based reformulation of the optimization problem and solve it iteratively using SCA.

\subsection{Closed-Form Cycle Time Allocation}
For fixed communication and computing resources, the three terms in (\ref{func D}) are linear in the time allocated to their respective stages. Their minimum is maximized by balancing the effective information delivered by the three stages.

\begin{proposition} \label{prop time balance}
For loop $k$ and cycle $t$, given a fixed resource allocation ${\bm\omega}^k_t$, the maximum of the CNER function $D^k_t({\bf T}^k_t,{\bm\omega}^k_t)$ under the cycle-time constraint (\ref{cnstr T}) is
\begin{equation}
 \widetilde D^k_t({\bm\omega}^k_t)=\frac{T^{\rm loop}}{\frac{1}{\rho^k r^{{\rm u},k}_tB^k_t}+\frac{\alpha^k}{\rho^k f^{{\rm c},k}_t}+\frac{1}{r^{{\rm d},k}_tB^k_t}}. \label{D time maximum}
\end{equation}
Let $\widetilde D^k_t=\widetilde D^k_t({\bm\omega}^k_t)$. The unique cycle-time allocation that maximizes the CNER is given by
\begin{equation}
 \widetilde T^{{\rm u},k}_t=\frac{\widetilde D^k_t}{\rho^k r^{{\rm u},k}_tB^k_t},\;\,
 \widetilde T^{{\rm c},k}_t=\frac{\alpha^k\widetilde D^k_t}{\rho^k f^{{\rm c},k}_t},\;\,
 \widetilde T^{{\rm d},k}_t=\frac{\widetilde D^k_t}{r^{{\rm d},k}_tB^k_t}. \label{T allocation}
\end{equation}
\end{proposition}
\begin{proof}
Consider a fixed resource allocation ${\bm\omega}^k_t$. For any feasible cycle-time allocation $\{T^{{\rm u},k}_t,T^{{\rm c},k}_t,T^{{\rm d},k}_t\}$, let $D^k_t$ denote its realized CNER. It follows from (\ref{func D}) that
\begin{align}
	& \left\{
	\renewcommand{\arraystretch}{1.3}
	\begin{array}{ll}
		D^k_t \leq \rho^k T^{{\rm u},k}_t r^{{\rm u},k}_t B^k_t, \\
		D^k_t \leq \rho^k T^{{\rm c},k}_t \frac{f^{{\rm c},k}_t}{\alpha^k}, \\
		D^k_t \leq T^{{\rm d},k}_t r^{{\rm d},k}_t B^k_t. \\
	\end{array}
	\right.
\end{align}
Constraint (\ref{cnstr T}) then implies
\begin{equation}
 D^k_t\left(\frac{1}{\rho^k r^{{\rm u},k}_tB^k_t}+\frac{\alpha^k}{\rho^k f^{{\rm c},k}_t}+\frac{1}{r^{{\rm d},k}_tB^k_t}\right)\leq T^{\rm loop}.
\end{equation}
Thus, $D^k_t\leq\widetilde D^k_t({\bm\omega}^k_t)$. It can be verified that the cycle-time allocation in (\ref{T allocation}) satisfies the cycle-time constraint with equality and attains the CNER $\widetilde D_t^k(\boldsymbol\omega_t^k)$; hence, it is optimal.

Conversely, any allocation $\{T^{{\rm u},k}_t,T^{{\rm c},k}_t,T^{{\rm d},k}_t\}$ that attains the CNER $\widetilde D^k_t({\bm\omega}^k_t)$ must satisfy
\begin{equation}
	T^{{\rm u},k}_t \geq \widetilde T^{{\rm u},k}_t,\;\,
	T^{{\rm c},k}_t \geq \widetilde T^{{\rm c},k}_t,\;\,
	T^{{\rm d},k}_t \geq \widetilde T^{{\rm d},k}_t,\;\,
	\forall k,t.
\end{equation}
Since $\widetilde T^{{\rm u},k}_t + \widetilde T^{{\rm c},k}_t + \widetilde T^{{\rm d},k}_t = T^{\rm loop}$, assigning strictly more time to any stage would violate the cycle-time constraint. This proves the uniqueness of the optimal cycle-time allocation in (\ref{T allocation}).
\end{proof}

Using the maximum CNER characterized in (\ref{D time maximum}), the problem in (\ref{p1}) can be rewritten as
\begingroup
\renewcommand{\minalignsep}{0pt}
\renewcommand{\mintagsep}{2pt}
\begin{subequations}\label{p time eliminated}
\begin{flalign}
 \makebox[3em][c]{$\displaystyle\min_{\substack{{\bf P}^k_{t|t}\succeq0\\ \widetilde D^k_t,{\bm\omega}^k_t\geq0}}$}\quad&\frac1K\sum_{k=1}^K L^k(\{{\bf P}^k_{t|t}\})&&\\
 \makebox[3em][c]{$\mathrm{s.t.}$}\quad&\frac12(\log_2\det{\bf P}^k_{1|0}-\log_2\det{\bf P}^k_{1|1})
 \leq\widetilde D^k_1,\ \forall k,\label{cnstr P11 D1_var}&&\\
 \nonumber&\frac12\log_2\frac{\det({\bf A}^k{\bf P}^k_{t|t}({\bf A}^k)^{\rm T}+{\bf\Sigma}_{\bf v}^k)}{\det{\bf P}^k_{t+1|t+1}} \leq \widetilde D^k_{t+1},&&\\
 &\hspace{14.0em}\forall k,\ t<T,\label{cnstr direct information}&&\\
 &\widetilde D^k_t=\widetilde D^k_t({\bm\omega}^k_t),\quad\forall k,t,\label{cnstr time service}&&\\
 &\text{(\ref{cnstr P11}), (\ref{cnstr Ptt}), (\ref{cnstr B})--(\ref{cnstr f_c}).}\nonumber&&
\end{flalign}
\end{subequations}
\endgroup
where $\widetilde D^k_t$ is a newly introduced scalar optimization variable that separates the control-information requirements from the resource relationship and simplifies the problem structure. The function $\widetilde D^k_t({\bm\omega}^k_t)$ in (\ref{cnstr time service}) is given by (\ref{D time maximum}). The cycle-time allocation variables have thus been eliminated.

\begin{corollary}\label{cor time elimination}
Problems (\ref{p1}) and (\ref{p time eliminated}) have the same optimal value, and feasible points can be mapped between them without changing the communication and computing resource allocations, control estimation error covariances, or LQR cost. If an optimal solution to either problem is attained, an optimal solution to the other can be recovered.
\end{corollary}
\begin{proof}
For any feasible point of (\ref{p1}) with positive stage rates, keep its resource allocations and control estimation error covariances fixed and set $\widetilde D^k_t=\widetilde D^k_t({\bm\omega}^k_t)$. By Proposition~\ref{prop time balance}, this value is no smaller than the original CNER. Hence, the information constraints remain satisfied, and the LQR cost is unchanged. Conversely, any feasible point of (\ref{p time eliminated}) yields a feasible cycle-time allocation through (\ref{T allocation}) at the same cost. Because both constructions preserve feasibility and the LQR cost, the two problems have the same optimal value. If an optimal solution to either problem is attained, the corresponding construction yields an optimal solution to the other, which proves the corollary.
\end{proof}

\subsection{Ergodic Rate Approximation}
After selecting the optimal closed-form cycle-time allocation in (\ref{T allocation}), the EIH-to-agent spectral efficiency in (\ref{D time maximum}) still contains the expectation in (\ref{r_d}). Following the random-matrix approximation in \cite{Feng2013}, we approximate it by
\begin{multline}
 \tilde r^{{\rm d},k}_t
 =\log_2\left(1+\frac{p^{{\rm d},k}_t(l^{{\rm d},k}_t)^2}{v^{{\rm d},k}_t\sigma^2}\right)+\log_2 v^{{\rm d},k}_t\\
 -\frac{p^{{\rm d},k}_t(l^{{\rm d},k}_t)^2\log_2{\rm e}}{v^{{\rm d},k}_t\sigma^2+p^{{\rm d},k}_t(l^{{\rm d},k}_t)^2}, \label{cnstr rt_var vtpt}
\end{multline}
where the auxiliary variable $v^{{\rm d},k}_t$ satisfies
\begin{equation}
 1-\frac{1}{v^{{\rm d},k}_t}
 =\frac{p^{{\rm d},k}_t(l^{{\rm d},k}_t)^2}{v^{{\rm d},k}_t\sigma^2+p^{{\rm d},k}_t(l^{{\rm d},k}_t)^2},
 \quad v^{{\rm d},k}_t\geq1.\label{cnstr vt pt 1}
\end{equation}
The fixed agent-to-EIH spectral efficiencies $r^{{\rm u},k}_t$ can be computed before resource optimization. The properties of this closed-form approximation are summarized in Lemma~\ref{lma rate structure}.

\begin{lemma}\label{lma rate structure}
For each $p^{{\rm d},k}_t\geq0$, (\ref{cnstr vt pt 1}) determines a unique $v^{{\rm d},k}_t\geq1$. The rate expression in (\ref{cnstr rt_var vtpt}) and the fixed-point constraint in (\ref{cnstr vt pt 1}) can be rewritten equivalently as follows:
\begin{align}
 \tilde r^{{\rm d},k}_t
 &=2\log_2 v^{{\rm d},k}_t+\big[(v^{{\rm d},k}_t)^{-1}-1\big]\log_2{\rm e}, \label{cnstr rt_var vt}
\end{align}
\begin{equation}
 v^{{\rm d},k}_t(v^{{\rm d},k}_t-1)
 =\frac{p^{{\rm d},k}_t(l^{{\rm d},k}_t)^2}{\sigma^2},
 \quad v^{{\rm d},k}_t\geq1.\label{cnstr vt pt 2}
\end{equation}
The rate in (\ref{cnstr rt_var vt}) is strictly increasing and concave as a function of $v^{{\rm d},k}_t\in[1,\infty)$.
\end{lemma}
\begin{proof}
Multiplying (\ref{cnstr vt pt 1}) by its positive denominators yields (\ref{cnstr vt pt 2}). At this equality,
\begin{equation}
 1+\frac{p^{{\rm d},k}_t(l^{{\rm d},k}_t)^2}{v^{{\rm d},k}_t\sigma^2}=v^{{\rm d},k}_t. \label{cnstr vt pt 3}
\end{equation}
Substituting (\ref{cnstr vt pt 1}) and (\ref{cnstr vt pt 3}) into (\ref{cnstr rt_var vtpt}) yields (\ref{cnstr rt_var vt}). Conversely, (\ref{cnstr vt pt 2}) implies (\ref{cnstr vt pt 1}) and (\ref{cnstr vt pt 3}), from which (\ref{cnstr rt_var vt}) can be rewritten as (\ref{cnstr rt_var vtpt}). Since $v(v-1)$ is continuous and strictly increases from zero to infinity on $[1,\infty)$, (\ref{cnstr vt pt 2}) has exactly one admissible solution for every nonnegative transmit power. Finally, temporarily omitting the indices, direct differentiation of (\ref{cnstr rt_var vt}) yields
\begin{align}
 \frac{d\tilde r}{dv}&=\frac{2v-1}{v^2}\log_2{\rm e}>0,\\
 \frac{d^2\tilde r}{dv^2}&=\frac{2(1-v)}{v^3}\log_2{\rm e}\leq0.
\end{align}
These results establish the asserted monotonicity and concavity.
\end{proof}

The subsequent analysis uses only the expressions in (\ref{cnstr rt_var vt}) and (\ref{cnstr vt pt 2}); in particular, the monotonicity and concavity of $\tilde r^{{\rm d},k}_t$ with respect to $v^{{\rm d},k}_t$ will be used in the next subsection.

After substituting the closed-form rate approximation into (\ref{cnstr time service}), $\tilde r^{{\rm d},k}_t$ and $B^k_t$ remain coupled through their reciprocal product, which complicates optimization. We therefore introduce the scalar auxiliary variable $z^{{\rm d},k}_t$, defined as
\begin{equation}
 z^{{\rm d},k}_t=\frac{1}{B^k_t\tilde r^{{\rm d},k}_t}. \label{z exact}
\end{equation}
Using the approximated EIH-to-agent spectral efficiency and the definition in (\ref{z exact}), the resource equality (\ref{cnstr time service}) in (\ref{p time eliminated}) can be rewritten as
\begin{equation}
 \frac{T^{\rm loop}}{\widetilde D^k_t}
 =\frac{1}{\rho^k r^{{\rm u},k}_tB^k_t}
 +\frac{\alpha^k}{\rho^k f^{{\rm c},k}_t}+z^{{\rm d},k}_t. \label{service equality}
\end{equation}
With the adopted rate approximation, the optimization problem becomes
\begin{align}
 \makebox[3em][c]{$\displaystyle\min_{\substack{{\bf P}^k_{t|t}\succeq0,\ v^{{\rm d},k}_t\\ \widetilde D^k_t,{\bm\omega}^k_t\geq0\\ \tilde r^{{\rm d},k}_t,z^{{\rm d},k}_t\geq0}}$}\quad&\frac1K\sum_{k=1}^K L^k(\{{\bf P}^k_{t|t}\})\label{p2}\\
 \makebox[3em][c]{$\mathrm{s.t.}$}\quad&\text{(\ref{cnstr P11}), (\ref{cnstr Ptt}), (\ref{cnstr B})--(\ref{cnstr f_c}), (\ref{cnstr P11 D1_var})--(\ref{cnstr direct information}),}\nonumber\\
 &\text{(\ref{cnstr rt_var vt}), (\ref{cnstr vt pt 2}), (\ref{z exact}), (\ref{service equality}).}\nonumber
\end{align}
Problem (\ref{p2}) remains nonconvex. The nonlinear auxiliary equalities (\ref{cnstr rt_var vt}), (\ref{cnstr vt pt 2}), (\ref{z exact}), and (\ref{service equality}) couple the rate parameters, communication and computing resources, and auxiliary CNER $\widetilde D^k_t$, while the information inequality (\ref{cnstr direct information}) contains the logarithm of a determinant ratio. These constraints motivate the inequality-based reformulation and SCA algorithm developed in the next subsection.

\subsection{Equivalent Inequality-Based Reformulation and SCA-Based Iterative Solution}
We first replace the nonlinear auxiliary equalities in (\ref{p2}) with inequalities. Specifically, constraints (\ref{cnstr rt_var vt})--(\ref{cnstr vt pt 2}) and (\ref{z exact})--(\ref{service equality}) are replaced, respectively, by
\begin{gather}
 \tilde r^{{\rm d},k}_t\leq2\log_2 v^{{\rm d},k}_t+\big[(v^{{\rm d},k}_t)^{-1}-1\big]\log_2{\rm e}, \label{cnstr rt_var vt ineq}\\
 v^{{\rm d},k}_t(v^{{\rm d},k}_t-1)\leq\frac{p^{{\rm d},k}_t(l^{{\rm d},k}_t)^2}{\sigma^2},\quad v^{{\rm d},k}_t\geq1, \label{cnstr vt pt 2 ineq}\\
 (z^{{\rm d},k}_tB^k_t\tilde r^{{\rm d},k}_t)^{1/3}\geq1, \label{cnstr zt rtBt}\\
 \frac{1}{\rho^k r^{{\rm u},k}_tB^k_t}+\frac{\alpha^k}{\rho^k f^{{\rm c},k}_t}+z^{{\rm d},k}_t\leq\frac{T^{\rm loop}}{\widetilde D^k_t}. \label{cnstr Dt_var zt}
\end{gather}
The resulting optimization problem is
\begin{align}
 \makebox[3em][c]{$\displaystyle\min_{\substack{{\bf P}^k_{t|t}\succeq0,\ v^{{\rm d},k}_t\\ \widetilde D^k_t,{\bm\omega}^k_t\geq0\\ \tilde r^{{\rm d},k}_t,z^{{\rm d},k}_t\geq0}}$}\quad&\frac1K\sum_{k=1}^K L^k(\{{\bf P}^k_{t|t}\})\label{p3}\\
 \makebox[3em][c]{$\mathrm{s.t.}$}\quad&\text{(\ref{cnstr P11}), (\ref{cnstr Ptt}), (\ref{cnstr B})--(\ref{cnstr f_c}),}\nonumber\\
 &\text{(\ref{cnstr P11 D1_var})--(\ref{cnstr direct information}), (\ref{cnstr rt_var vt ineq})--(\ref{cnstr Dt_var zt}).}\nonumber
\end{align}

\begin{corollary}\label{cor auxiliary exactness}
Under the adopted rate approximation, problems (\ref{p2}) and (\ref{p3}) have the same optimal value, and feasible points can be mapped between them without changing the communication and computing resource allocations, control estimation error covariances, or LQR cost. If an optimal solution to either problem is attained, an optimal solution to the other can be recovered.
\end{corollary}
\begin{proof}
For any feasible point of (\ref{p2}), keep all variables unchanged. Its auxiliary equalities imply the inequalities in (\ref{p3}), so the point is feasible for (\ref{p3}) with the same LQR cost. Conversely, for any feasible point of (\ref{p3}), keep its resource allocations and control estimation error covariances fixed and construct
\begin{align}
 \widehat v^{{\rm d},k}_t
 &=\frac{1+\sqrt{1+4p^{{\rm d},k}_t(l^{{\rm d},k}_t)^2/\sigma^2}}2,\\
 \widehat{\tilde r}^{{\rm d},k}_t
 &=2\log_2\widehat v^{{\rm d},k}_t+\big[(\widehat v^{{\rm d},k}_t)^{-1}-1\big]\log_2{\rm e},\\
 \widehat z^{{\rm d},k}_t&=\frac1{B^k_t\widehat{\tilde r}^{{\rm d},k}_t},\\
 \widehat{\widetilde D}^k_t
 &=\frac{T^{\rm loop}}{\frac1{\rho^k r^{{\rm u},k}_tB^k_t}+\frac{\alpha^k}{\rho^k f^{{\rm c},k}_t}+\widehat z^{{\rm d},k}_t}.
\end{align}
By Lemma~\ref{lma rate structure}, the first two constructed variables satisfy (\ref{cnstr rt_var vt})--(\ref{cnstr vt pt 2}) at the fixed transmit power. Since $v(v-1)$ is strictly increasing for $v\geq1$, (\ref{cnstr vt pt 2 ineq}) implies $\widehat v^{{\rm d},k}_t\geq v^{{\rm d},k}_t$. Combining the spectral-efficiency monotonicity in Lemma~\ref{lma rate structure} with (\ref{cnstr rt_var vt ineq}) then gives $\widehat{\tilde r}^{{\rm d},k}_t\geq\tilde r^{{\rm d},k}_t>0$. Constraint (\ref{cnstr zt rtBt}) further yields
\begin{equation}
 \widehat z^{{\rm d},k}_t
 \leq\frac1{B^k_t\tilde r^{{\rm d},k}_t}\leq z^{{\rm d},k}_t.
\end{equation}
Using (\ref{cnstr Dt_var zt}) and the positivity of all denominators, we obtain
\begin{equation}
 \frac{T^{\rm loop}}{\widehat{\widetilde D}^k_t}
 \leq\frac1{\rho^k r^{{\rm u},k}_tB^k_t}
 +\frac{\alpha^k}{\rho^k f^{{\rm c},k}_t}+z^{{\rm d},k}_t
 \leq\frac{T^{\rm loop}}{\widetilde D^k_t},
\end{equation}
so $\widehat{\widetilde D}^k_t\geq \widetilde D^k_t$. The constructed variables satisfy all four auxiliary equalities by definition. Increasing $\widetilde D^k_t$ preserves (\ref{cnstr P11 D1_var}) and (\ref{cnstr direct information}). All remaining constraints involve only the unchanged communication and computing resource allocations or control estimation error covariances, and the LQR objective in (\ref{func L}) depends only on the unchanged covariances. Thus, the constructed point is feasible for (\ref{p2}) with the same objective value. Because both constructions preserve feasibility and the LQR cost, the two problems have the same optimal value. If an optimal solution to either problem is attained, the corresponding construction yields an optimal solution to the other, which proves the corollary.
\end{proof}

We next examine the convexity of the constraints in (\ref{p3}). The covariance constraints (\ref{cnstr P11}) and (\ref{cnstr Ptt}) and the resource constraints (\ref{cnstr B})--(\ref{cnstr f_c}) are affine. Constraint (\ref{cnstr rt_var vt ineq}) is convex by the concavity established in Lemma~\ref{lma rate structure}; (\ref{cnstr vt pt 2 ineq}) is a convex quadratic inequality; and (\ref{cnstr zt rtBt}) is convex because the geometric mean is concave in $z^{{\rm d},k}_t$, $B^k_t$, and $\tilde r^{{\rm d},k}_t$. In (\ref{cnstr Dt_var zt}), the convex reciprocal $T^{\rm loop}/\widetilde D^k_t$ appears on the right-hand side. Although the left-hand side is convex on the positive domain, the overall constraint is generally nonconvex.

For the information constraints (\ref{cnstr P11 D1_var})--(\ref{cnstr direct information}), $\log_2\det{\bf P}$ is concave on the positive-definite cone \cite[Prop.~8.6.17(xxxviii)]{Bernstein2009}. Since ${\bf P}^k_{1|0}$ is fixed, the left-hand side of (\ref{cnstr P11 D1_var}) is a constant plus the convex function $-\frac12\log_2\det{\bf P}^k_{1|1}$; hence, (\ref{cnstr P11 D1_var}) is a convex constraint. Constraint (\ref{cnstr direct information}) additionally contains the prediction log-determinant. For fixed ${\bf A}^k$ and ${\bf\Sigma}_{\bf v}^k$, $\log_2\det({\bf A}^k{\bf P}({\bf A}^k)^{\rm T}+{\bf\Sigma}_{\bf v}^k)$ is concave in symmetric ${\bf P}$ on the domain where its matrix argument is positive definite \cite[Secs.~3.1.5 and 3.2.2]{Boyd2004}. Constraint (\ref{cnstr direct information}) combines two concave log-determinants involving different control estimation error covariances and is generally nonconvex.

To address the nonconvex constraints (\ref{cnstr Dt_var zt}) and (\ref{cnstr direct information}), we adopt SCA. The nonlinear terms responsible for nonconvexity are replaced by their first-order Taylor expansions, and the resulting convex subproblems are solved iteratively. At iteration $i$, superscript $[i]$ denotes the current feasible point.

For (\ref{cnstr direct information}), linearizing the prediction log-determinant term around the current iterate yields
\begin{multline}
 \frac12\log_2\frac{\det({\bf A}^k{\bf P}^{k,[i]}_{t|t}({\bf A}^k)^{\rm T}+{\bf\Sigma}_{\bf v}^k)}{\det{\bf P}^k_{t+1|t+1}}
 +\frac{\log_2{\rm e}}2{\rm Tr}\!\big[({\bf A}^k)^{\rm T}\\
 ({\bf A}^k{\bf P}^{k,[i]}_{t|t}({\bf A}^k)^{\rm T}+{\bf\Sigma}_{\bf v}^k)^{-1}{\bf A}^k({\bf P}^k_{t|t}-{\bf P}^{k,[i]}_{t|t})\big]
 \leq\widetilde D^k_{t+1}. \label{cnstr direct information iter}
\end{multline}
For (\ref{cnstr Dt_var zt}), replacing $1/\widetilde D^k_t$ with its first-order Taylor expansion at $\widetilde D^{k,[i]}_t$ yields
\begin{equation}
 \frac1{\rho^k r^{{\rm u},k}_tB^k_t}+\frac{\alpha^k}{\rho^k f^{{\rm c},k}_t}+z^{{\rm d},k}_t
 \leq T^{\rm loop}\frac{2\widetilde D^{k,[i]}_t-\widetilde D^k_t}{(\widetilde D^{k,[i]}_t)^2}. \label{cnstr Dt_var zt iter}
\end{equation}
Replacing (\ref{cnstr direct information}) and (\ref{cnstr Dt_var zt}) with (\ref{cnstr direct information iter}) and (\ref{cnstr Dt_var zt iter}), respectively, gives the convex subproblem
\begin{align}
 \makebox[3em][c]{$\displaystyle\min_{\substack{{\bf P}^k_{t|t}\succeq0,\ v^{{\rm d},k}_t\\ \widetilde D^k_t,{\bm\omega}^k_t\geq0\\ \tilde r^{{\rm d},k}_t,z^{{\rm d},k}_t\geq0}}$}\quad&\frac1K\sum_{k=1}^K L^k(\{{\bf P}^k_{t|t}\})\label{p4}\\
 \makebox[3em][c]{$\mathrm{s.t.}$}\quad&\text{(\ref{cnstr P11}), (\ref{cnstr Ptt}), (\ref{cnstr B})--(\ref{cnstr f_c}), (\ref{cnstr P11 D1_var}),}\nonumber\\
 &\text{(\ref{cnstr rt_var vt ineq})--(\ref{cnstr zt rtBt}), (\ref{cnstr direct information iter})--(\ref{cnstr Dt_var zt iter}).}\nonumber
\end{align}
For numerical implementation, we use CVX with a suitable conic solver. Because CVX's disciplined convex programming rules do not recognize the right-hand side of (\ref{cnstr rt_var vt ineq}) as concave in its displayed form, we also linearize its reciprocal term at $v^{{\rm d},k,[i]}_t$ and replace (\ref{cnstr rt_var vt ineq}) with
\begin{equation}
 \tilde r^{{\rm d},k}_t\leq2\log_2 v^{{\rm d},k}_t
 +\left[\frac{2v^{{\rm d},k,[i]}_t-v^{{\rm d},k}_t}{(v^{{\rm d},k,[i]}_t)^2}-1\right]\log_2{\rm e}. \label{cnstr rate iter}
\end{equation}

Algorithm~\ref{algo 1} summarizes the proposed solution. At each iteration, the mean control cost is evaluated directly as
\begin{equation}
 L^{{\rm mean},[i]}=\frac1K\sum_{k=1}^K L^k(\{{\bf P}^{k,[i]}_{t|t}\}), \label{mean cost iterate}
\end{equation}
where each $L^k$ is given by (\ref{func L}).
\begin{algorithm}[H]
\caption{Iterative Optimization for Finite-Horizon Closed-Loop Control}\label{algo 1}
\begin{algorithmic}[1]
 \STATE Choose a feasible point of (\ref{p3}) in the stated domain, denote all its variable values by superscript $[0]$, and set $i=0$.
 \STATE Evaluate $L^{{\rm mean},[0]}$ from (\ref{mean cost iterate}).
 \REPEAT
 \STATE Solve (\ref{p4}) with (\ref{cnstr rt_var vt ineq}) replaced by (\ref{cnstr rate iter}), using the control estimation error covariances, $\widetilde D$, and $v$ at iteration $i$ as the expansion centers.
 \STATE Verify the feasibility and domain of the returned solution, denote all returned variable values by superscript $[i+1]$, and evaluate $L^{{\rm mean},[i+1]}$ from (\ref{mean cost iterate}).
 \STATE Set $\delta=\left|L^{{\rm mean},[i+1]}-L^{{\rm mean},[i]}\right|/\max\{1,|L^{{\rm mean},[i]}|\}$.
 \STATE $i\leftarrow i+1$.
 \UNTIL{$\delta<\epsilon$ or the iteration limit is reached}
 \STATE Recover the auxiliary variables using the construction in Corollary~\ref{cor auxiliary exactness}.
 \STATE Recover the cycle-time allocation from (\ref{T allocation}) using $\widehat{\widetilde D}^k_t$ and the adopted EIH-to-agent spectral efficiency $\widehat{\tilde r}^{{\rm d},k}_t$.
\end{algorithmic}
\end{algorithm}

The following proposition establishes the convergence property of Algorithm~\ref{algo 1}.
\begin{proposition} \label{prop direct convergence}
Suppose Algorithm~\ref{algo 1} starts from a feasible point of (\ref{p3}) in the stated domain, and each implemented convex subproblem admits an optimal solution in its domain and is solved to optimality. Then every iterate remains feasible for (\ref{p3}), and
\begin{equation}
 L^{{\rm mean},[i+1]}\leq L^{{\rm mean},[i]}.
\end{equation}
Consequently, the objective-value sequence converges because it is nonincreasing and bounded below by the nonnegative LQR cost.
\end{proposition}
\begin{proof}
For ${\bf X},{\bf X}_i\succ0$, concavity of the log-determinant implies
\begin{equation}
 \log_2\det{\bf X}_i+(\log_2{\rm e}){\rm Tr}\!\left[{\bf X}_i^{-1}({\bf X}-{\bf X}_i)\right]
 \geq\log_2\det{\bf X}. \label{bound logdet tangent}
\end{equation}
Taking ${\bf X}={\bf A}^k{\bf P}^k_{t|t}({\bf A}^k)^{\rm T}+{\bf\Sigma}_{\bf v}^k$ and evaluating ${\bf X}_i$ at ${\bf P}^{k,[i]}_{t|t}$ shows that (\ref{cnstr direct information iter}) implies (\ref{cnstr direct information}).

For $x,x_i>0$, convexity of the reciprocal function implies
\begin{equation}
 \frac1x\geq\frac1{x_i}-\frac{x-x_i}{x_i^2}=\frac{2x_i-x}{x_i^2}. \label{bound reciprocal tangent}
\end{equation}
Applying (\ref{bound reciprocal tangent}) to $1/\widetilde D^k_t$ and $1/v^{{\rm d},k}_t$ shows that (\ref{cnstr Dt_var zt iter}) and (\ref{cnstr rate iter}) imply (\ref{cnstr Dt_var zt}) and (\ref{cnstr rt_var vt ineq}), respectively. Thus, every feasible point of the implemented subproblem is feasible for (\ref{p3}). At the current iterate, each of the three approximations coincides with the original expression. Therefore, the current feasible point also satisfies the constraints of the next convex subproblem. Starting from the assumed initialization, these two properties establish recursive feasibility.

The current iterate is a feasible candidate for the implemented subproblem, and the next iterate minimizes the same objective. Together with the nonnegative LQR cost, this yields
\begin{equation}
 0\leq L^{{\rm mean},[i+1]}\leq L^{{\rm mean},[i]}\leq L^{{\rm mean},[0]}. \label{bounded objective descent}
\end{equation}
The objective sequence is therefore nonincreasing and bounded below, with $\lim_{i\to\infty}L^{{\rm mean},[i]}=\inf_{i\geq0}L^{{\rm mean},[i]}\geq0$. This proves the convergence of the objective-value sequence generated by Algorithm~\ref{algo 1}.
\end{proof}

We next analyze the computational complexity of Algorithm~\ref{algo 1}. Here, $\widetilde{\mathcal O}(\cdot)$ denotes an asymptotic upper bound with logarithmic factors suppressed. The variables and constraints of each convex subproblem have a total scalar dimension of $\widetilde{\mathcal O}(KTn^2)$. Introducing auxiliary variables for the conic representation does not change this order. Under a dense interior-point model with suitable interior initialization, each Newton step requires $\widetilde{\mathcal O}((KTn^2)^3)$ operations. Using a conservative barrier-parameter bound of $\widetilde{\mathcal O}(KTn^2)$, the number of Newton steps required to solve one convex subproblem is bounded by $\widetilde{\mathcal O}(\sqrt{KTn^2})$ \cite[Ch.~11 and App.~C]{Boyd2004}. Thus, the computational complexity per SCA iteration is $\widetilde{\mathcal O}((KTn^2)^{3.5})$. Let $I$ denote the number of SCA iterations. The total computational complexity of Algorithm~\ref{algo 1} is therefore conservatively estimated as $\widetilde{\mathcal O}\!\left(I(KTn^2)^{3.5}\right)$.

The joint optimization of resource allocation and control estimation error covariances can incur substantial computational cost, particularly as the number of closed loops, the control horizon, and the state dimension increase. By linking resource allocation to control performance across cycles, the proposed method is intended primarily for offline resource planning. Its recursive feasibility and objective-value convergence are established under the conditions in Proposition~\ref{prop direct convergence}. Developing lower-complexity algorithms while retaining the benefits of finite-horizon design remains an important direction for future work.

\section{Simulation Results and Discussion}\label{sec:simulations}
In this section, simulation results are presented to evaluate the performance of the proposed scheme. Unless otherwise specified, the following parameters are used. We consider an EIH-enabled IoA system with $K=5$ cooperative rescue tasks, each executed by a distinct pair of agents in an ${\bf SC^3}$ loop. The duration of each ${\bf SC^3}$ cycle is set to $T^{\rm loop} = 0.1$~s. To capture the mission time constraint, we focus on system performance over a finite horizon of $T = 20$ cycles. The AAV is assumed to remain fixed at $[0,0,200]$~m. The ten embodied AI agents are randomly distributed within a circular area of radius 3000~m centered at the origin at zero altitude.
% After each cycle, the positions of the agents executing rescue actions are assumed to change in random directions, with the distance randomly selected from the range [0,1.5] m.

To keep the numerical study computationally tractable, we consider small-scale illustrative control systems. The entries of the state-transition matrix $\mathbf{A}^k \in \mathbb{R}^{10 \times 10}$ and the control-input matrix $\mathbf{B}^k \in \mathbb{R}^{10 \times 10}$ are uniformly drawn from the interval $[-3,3]$. The system-noise covariance ${\bf \Sigma}_{\bf v}^k$ is generated by applying a random orthogonal similarity transformation to a diagonal matrix whose diagonal entries are uniformly drawn from $[0.1,5.0]$. The initial state covariance $\mathbf{P}_{1|0}^k$ is constructed in the same manner, with diagonal entries uniformly drawn from $[10,30]$. The state and control weighting matrices are $\mathbf{Q}^k_t = \mathbf{R}^k_t = \mathbf{I}_{10}$ for $t=1,\ldots,T$.

The total communication and computing resource budgets are selected to place the above control systems in a resource-constrained regime. These relatively small budgets are used for the illustrative study and are not intended to represent the full communication bandwidth or computing capacity of a practical EIH. For the communication parameters, the total bandwidth is set to $B^{\rm max} = 1.00$~kHz. The agent-to-EIH transmit power is $p^{{\rm u},k} = 0.5$~W for each $U_k^{\rm s}$, and the maximum total EIH transmit power is $p^{\rm d,max} = 10.0$~W. The noise power is $\sigma^2 = -144$~dBm. The large-scale channel parameters are $(\eta_{\rm LoS},\eta_{\rm NLoS},a,b) = (0.2,24,4.88,0.429)$. The first two values are the mean excess losses (in dB) for the suburban case at 5.8~GHz \cite[Table~II]{AlHouraniGlobecom2014}. The carrier frequency is $f = 5.8$~GHz, and the speed of light is $c = 3\times 10^8$~m/s. For the computing parameters, the maximum total computing frequency is $f^{\rm c,max} = 0.01 \times 10^9$ CPU cycles/s. For the illustrative inference tasks, the computing intensity and perception-to-action conversion ratio are set to $\alpha^k = 1 \times 10^3$ CPU cycles/bit and $\rho^k = 0.2$, respectively, for all loops.

\begin{figure}[t]
	\centering
	\includegraphics[width=0.9\columnwidth]{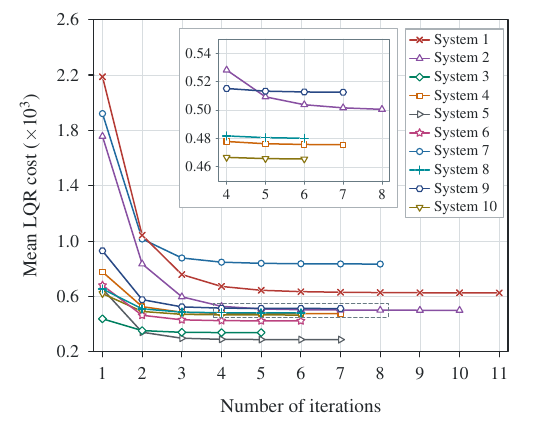}
	\caption{Mean LQR cost $L^{{\rm mean},[i]}$ versus iteration index $i$ for the proposed scheme in ten randomly generated systems.}
	\label{fig convergence}
\end{figure}

Fig.~\ref{fig convergence} shows the convergence performance of the proposed scheme. Specifically, we randomly generate ten sets of system parameters, each comprising $\{\mathbf{A}^k,\mathbf{B}^k,{\bf \Sigma}_{\bf v}^k,\mathbf{P}_{1|0}^k\}$ and the agent positions, and record the mean LQR cost at each iteration of Algorithm~\ref{algo 1}. In all ten systems, the mean LQR cost decreases monotonically, which is consistent with Proposition~\ref{prop direct convergence}. For each system, the decrease from the first to the third iteration accounts for more than 90\% of the total decrease from the first to the final iteration. Algorithm~\ref{algo 1} reaches the prescribed stopping criterion within 11 iterations in all ten cases.

\begin{figure}[t]
	\centering
	\includegraphics[width=0.9\columnwidth]{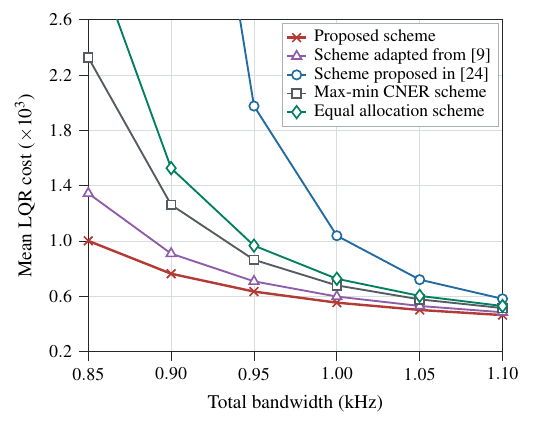}
	\caption{Mean LQR cost $L^{\rm mean}$ of the $K$ closed loops versus the total bandwidth $B^{\rm max}$ for different closed-loop optimization schemes.}
	\label{fig cmp_CL_Bw}
\end{figure}

In Fig.~\ref{fig cmp_CL_Bw}, we compare the proposed scheme with four closed-loop optimization benchmarks, which are implemented as follows.
\begin{itemize}
	\item \textit{Scheme adapted from \cite{RW3-07}:} For each closed loop, a target CNER sequence is first obtained by minimizing the directed information required to meet a prescribed finite-horizon LQR cost target. The shared resources are then allocated to balance the competing CNER requirements of the loops under the total resource constraints.
	\item \textit{Scheme in \cite{RW2-07}:} Based on the tradeoff between the asymptotic LQR cost and CNER, this scheme jointly optimizes the allocation of communication and computing resources to minimize the mean asymptotic LQR cost across all closed loops. The resulting resource allocation is applied in every cycle.
	\item \textit{Max-min CNER scheme:} This scheme maximizes the minimum CNER across all closed loops in each cycle.
	\item \textit{Equal-allocation scheme:} This scheme allocates the communication and computing resources equally among the closed loops in each cycle.
\end{itemize}
As shown in Fig.~\ref{fig cmp_CL_Bw}, the proposed scheme achieves a lower mean LQR cost than the scheme adapted from \cite{RW3-07}. Specifically, following the formulation in \cite{RW3-07}, we determine each loop's target CNER sequence by minimizing the directed information required to meet a prescribed finite-horizon LQR cost target. In our adaptation to the multi-loop setting, the shared resources are then allocated in each cycle to maximize the minimum achieved-to-target CNER ratio across the loops. The adapted scheme thus seeks a compromise among the competing CNER requirements of individual loops, whereas the proposed scheme jointly optimizes resource allocation across loops and cycles to directly minimize the mean finite-horizon LQR cost. The proposed scheme also outperforms the max-min CNER scheme because the latter does not explicitly account for differences in control characteristics among the loops. In particular, the same increase in CNER can yield different reductions in finite-horizon LQR cost for different loops. Therefore, maximizing the minimum CNER does not necessarily minimize the mean LQR cost. By contrast, the proposed scheme incorporates these differences into resource allocation through the finite-horizon LQR objective. Moreover, the proposed scheme substantially outperforms the scheme in \cite{RW2-07}. In our implementation of \cite{RW2-07}, bandwidth, EIH transmit power, and computing frequency are jointly optimized to minimize the lower bound on the mean asymptotic LQR cost derived from the rate--cost relationship in \cite[Eq.~(15)]{RW2-07}. The performance gap arises mainly because this asymptotic objective does not explicitly account for finite-horizon performance. The gain of the proposed scheme becomes more pronounced as the bandwidth budget decreases, demonstrating its effectiveness under resource-constrained conditions. On average, the proposed scheme reduces the mean LQR cost by 24\% compared with the four benchmarks.

\begin{figure}[t]
	\centering
	\includegraphics[width=0.9\columnwidth]{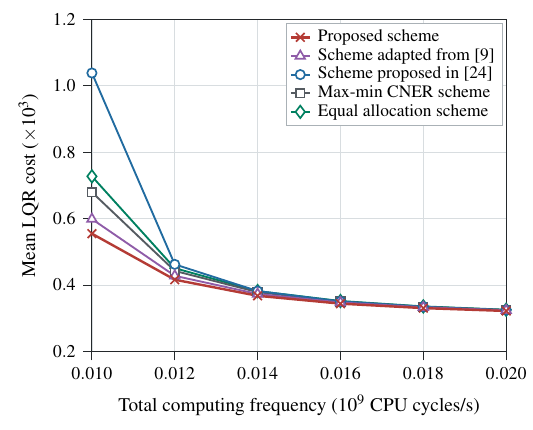}
	\caption{Mean LQR cost $L^{\rm mean}$ of the $K$ closed loops versus the total computing frequency $f^{\rm c,max}$ for different closed-loop optimization schemes.}
	\label{fig cmp_CL_fc}
\end{figure}

Fig.~\ref{fig cmp_CL_fc} illustrates the mean LQR cost achieved by the proposed and benchmark schemes for different total computing frequencies. When computing resources are limited, the mean LQR cost of all schemes decreases sharply as the total computing frequency increases, indicating that computing resources constitute the performance bottleneck. As the total computing frequency increases further, the decrease in cost becomes more gradual, suggesting that computing resources are no longer the dominant bottleneck. Over the entire range of total computing frequencies considered, the proposed scheme consistently outperforms the benchmarks, with a more pronounced gain when computing resources are scarce.

\begin{figure}[t]
	\centering
	\includegraphics[width=0.9\columnwidth]{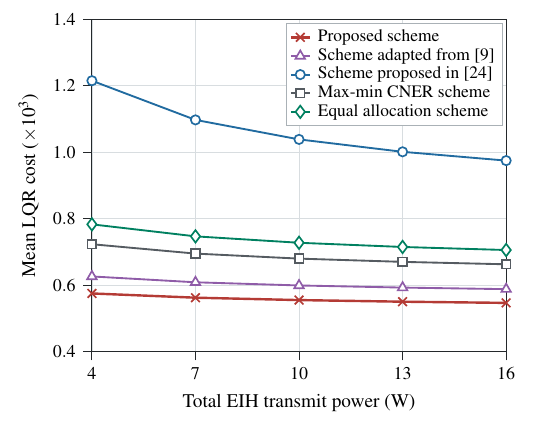}
	\caption{Mean LQR cost $L^{\rm mean}$ of the $K$ closed loops versus the total EIH transmit power $p^{\rm d,max}$ for different closed-loop optimization schemes.}
	\label{fig cmp_CL_pd}
\end{figure}

As shown in Fig.~\ref{fig cmp_CL_pd}, the proposed scheme also achieves the lowest mean LQR cost under different total EIH transmit-power budgets. Moreover, increasing the total EIH transmit power yields smaller performance gains than increasing the bandwidth or computing frequency. This suggests that, under this simulation setting, the EIH-to-agent links operate in the high signal-to-noise ratio (SNR) regime, and transmit power is therefore not the primary performance bottleneck.

\begin{figure}[t]
	\centering
	\includegraphics[width=0.9\columnwidth]{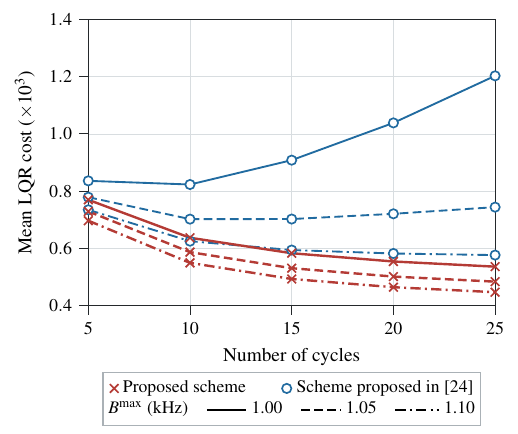}
	\caption{Mean LQR cost $L^{\rm mean}$ of the $K$ closed loops versus the number of cycles $T$ and the total bandwidth $B^{\rm max}$ for different closed-loop optimization schemes.}
	\label{fig cmp_CL_T}
\end{figure}

In Fig.~\ref{fig cmp_CL_T}, we specifically compare the proposed finite-horizon optimization scheme with the scheme based on the asymptotic rate--cost tradeoff \cite{RW2-07} under different numbers of closed-loop cycles and bandwidth budgets. For the same bandwidth budget, the proposed scheme consistently achieves a lower LQR cost across all cycle numbers, further demonstrating the benefit of explicitly accounting for the finite horizon. For the proposed scheme, the cost decreases monotonically as the number of cycles increases. This behavior arises because initial transients and initial-state uncertainty contribute significantly over short horizons, whereas their contribution to the time-averaged cost diminishes as the closed loops approach steady state. In contrast, the scheme in \cite{RW2-07} exhibits nonmonotonic behavior at 1.00 and 1.05~kHz, while its cost decreases more gradually at 1.10~kHz. These different trends reflect the distinction between asymptotic resource optimization and finite-horizon performance evaluation. Specifically, the scheme in \cite{RW2-07} allocates resources according to an asymptotic rate--cost criterion, whereas its achieved finite-horizon LQR cost also depends on the initial-state uncertainty and the number of control cycles. The increasing mean LQR cost observed for the scheme in \cite{RW2-07} may arise when the CNER allocated to some loops is insufficient to ensure stability, causing their state covariances to grow as the horizon increases. Alternatively, the mean LQR cost may approach a finite value corresponding to the average asymptotic cost across all loops. These results indicate that directly applying a resource allocation scheme based on the asymptotic rate--cost tradeoff may not ensure satisfactory finite-horizon control performance, underscoring the importance of explicitly accounting for the finite number of control cycles.

\begin{figure}[t]
	\centering
	\includegraphics[width=0.9\columnwidth]{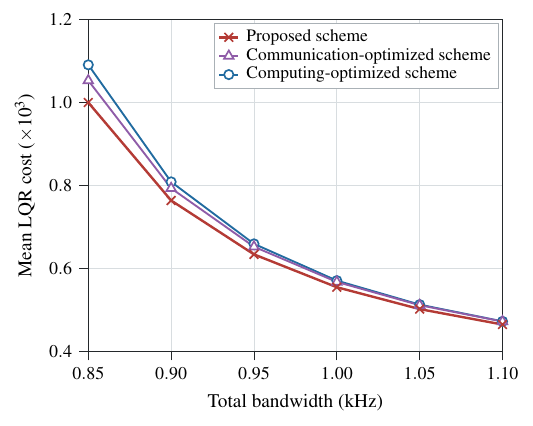}
	\caption{Mean LQR cost $L^{\rm mean}$ of the $K$ closed loops versus the total bandwidth $B^{\rm max}$ for the proposed scheme and two partially optimized schemes.}
	\label{fig cmp_part}
\end{figure}

Fig.~\ref{fig cmp_part} further compares the proposed scheme with two partially optimized schemes. The communication-optimized scheme allocates computing resources equally among the closed loops while optimizing the communication resource allocation, whereas the computing-optimized scheme allocates communication bandwidth and EIH transmit power equally while optimizing the computing resource allocation. The proposed scheme achieves a lower mean LQR cost than both partially optimized schemes. This result highlights the need to jointly optimize the communication and computing resource allocations together with the control estimation error covariances, rather than optimizing individual components in isolation.

\begin{figure}[t]
	\centering
	\includegraphics[width=0.9\columnwidth]{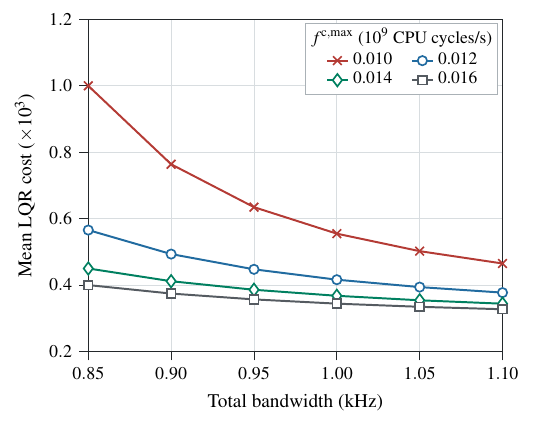}
	\caption{Mean LQR cost $L^{\rm mean}$ of the $K$ closed loops achieved by the proposed scheme versus the total bandwidth $B^{\rm max}$ and total computing frequency $f^{\rm c,max}$.}
	\label{fig prm_Bwfc}
\end{figure}

We next analyze the sensitivity of the proposed scheme to different system parameters. First, Fig.~\ref{fig prm_Bwfc} shows the mean LQR cost as a function of the total bandwidth and total computing frequency. In general, the mean LQR cost decreases as either parameter increases because additional communication and computing resources increase the attainable CNER of each loop in each cycle, thereby improving state estimation and closed-loop control performance. However, the reduction in mean LQR cost when $f^{\rm c,max}$ increases from $0.014$ to $0.016$ (in units of $10^9$ CPU cycles/s) is substantially smaller than that when it increases from $0.010$ to $0.012$. This is because the computing resources approach sufficiency, and communication resources become the performance bottleneck.

\begin{figure}[t]
	\centering
	\includegraphics[width=0.9\columnwidth]{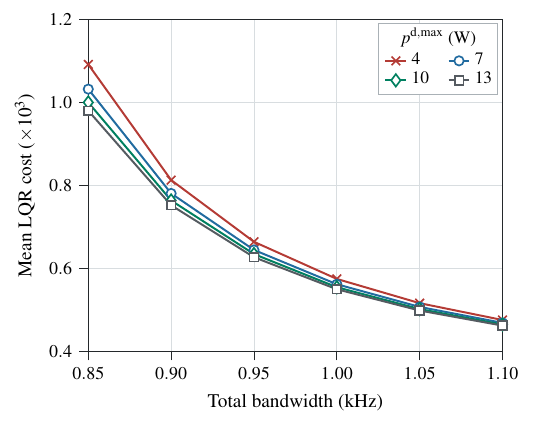}
	\caption{Mean LQR cost $L^{\rm mean}$ of the $K$ closed loops achieved by the proposed scheme versus the total bandwidth $B^{\rm max}$ and total EIH transmit power $p^{\rm d,max}$.}
	\label{fig prm_Bwpd}
\end{figure}

Fig.~\ref{fig prm_Bwpd} shows the mean LQR cost achieved by the proposed scheme as a function of the total bandwidth and total EIH transmit power. Although increasing the transmit power improves performance, the gain is relatively small compared with that obtained by increasing the bandwidth. This observation further indicates that transmit power is not the bottleneck of the system's communication capability under the considered settings.

\begin{figure}[t]
	\centering
	\includegraphics[width=0.86\columnwidth]{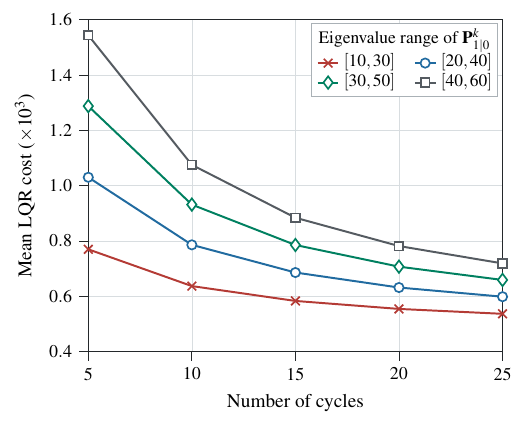}
	\caption{Mean LQR cost $L^{\rm mean}$ of the $K$ closed loops achieved by the proposed scheme versus the number of cycles $T$ and the initial state covariance ${\bf P}^k_{1|0}$.}
	\label{fig prm_P10}
\end{figure}

Fig.~\ref{fig prm_P10} illustrates the impact of the initial state covariance on the control performance of the proposed scheme. Specifically, we increase the eigenvalues of the baseline initial state covariance by 10, 20, and 30, yielding eigenvalue ranges of $[20,40]$, $[30,50]$, and $[40,60]$, respectively, compared with the baseline range of $[10,30]$. We then compare the mean LQR cost versus the number of cycles under these settings. A larger initial state covariance leads to a higher mean LQR cost because it implies greater initial-state uncertainty, while the system's ability to regulate the state is limited over a finite horizon. Furthermore, the cost gaps among the different initial covariance settings narrow as the number of control cycles increases. This trend is consistent with the diminishing contribution of initial-state uncertainty to the time-averaged LQR cost over longer horizons.

\section{Conclusion}\label{sec:conclusion}
In this paper, we have investigated mission-time-constrained ${\bf SC^3}$ co-design for an EIH-enabled IoA system supporting emergency rescue. By treating the ${\bf SC^3}$ closed loop as the basic operational unit and adopting closed-loop control performance over the available mission time as the design criterion, the proposed framework explicitly accounts for transient behavior and resource competition among multiple loops. We have jointly optimized the cycle-time allocation, bandwidth allocation, EIH transmit power, computing frequency, and control estimation error covariances across loops and cycles to minimize the mean finite-horizon LQR cost. We have derived the optimal cycle-time allocation in closed form, adopted a deterministic approximation of the ergodic rate, obtained an equivalent inequality-based reformulation, and developed an iterative SCA algorithm. Simulation results have shown that, given the same total resource budgets, the proposed scheme reduces the mean LQR cost by 24\% on average compared with four benchmarks. These results demonstrate the effectiveness of mission-time-constrained co-design in improving closed-loop control performance under the resource-constrained settings considered.

\vfill

\end{document}